\documentclass[journal]{IEEEtran}
\usepackage{stfloats}
\usepackage{amsthm}
\usepackage{amsmath}
\newcommand{\mathbbm}[1]{\mathbf{#1}}
\usepackage{mathrsfs}
\usepackage[numbers,sort&compress]{natbib}
\usepackage{bm,epsfig,amsthm,url}
\usepackage{indentfirst} 
\usepackage{amssymb}
\usepackage{amsfonts}
\usepackage{epstopdf}
\usepackage{algorithm}
\usepackage{algorithmic}
\usepackage[caption=false,font=footnotesize]{subfig}
\usepackage{xcolor}
\usepackage{makecell}
\usepackage{mathtools}

\usepackage{hyperref}
\usepackage{balance}
\usepackage{multirow}

\def\BibTeX{{\rm B\kern-.05em{\sc i\kern-.025em b}\kern-.08em
    T\kern-.1667em\lower.7ex\hbox{E}\kern-.125emX}}
\usepackage{graphicx}
\usepackage{epstopdf}

\begin{document}
\title{Environment-Aware Beam Prediction under Asynchronous Multimodal Observations}
\author{Kehui Li, Binggui Zhou, Feifei Gao, Guanghua Yang, and Shaodan Ma

\thanks{
Kehui Li is with the School of Intelligent Systems Science and Engineering, Jinan University, Zhuhai 519070, China; and also with the State Key Laboratory of Internet of Things for Smart City and the Department of Electrical and Computer Engineering, University of Macau, Macao 999078, China (e-mails: yc47997@um.edu.mo).}

\thanks{
Binggui Zhou is with the Department of Computer Science, Delft University of Technology, Delft 2628 CD, The Netherlands (e-mail: bingguizhou@tudelft.nl).}

\thanks{
Feifei Gao is with the Institute for Artificial Intelligence, Tsinghua University (THUAI), State Key Lab of Intelligent Technologies and Systems, Tsinghua University, Beijing National Research Center for Information Science and Technology (BNRist), and Department of Automation, Tsinghua University, Beijing 100084, China (e-mail: feifeigao@ieee.org).}

\thanks{
Guanghua Yang is with the School of Intelligent Systems Science and Engineering and the GBA and B\&R International Joint Research Center for Smart Logistics, Jinan University, Zhuhai 519070, China (e-mail: ghyang@jnu.edu.cn).}

\thanks{
Shaodan Ma is with the State Key Laboratory of Internet of Things for Smart City and the Department of Electrical and Computer Engineering, University of Macau, Macao 999078, China (e-mail: shaodanma@um.edu.mo).}
}
\maketitle

\begin{abstract}
In millimeter-wave (mmWave) communication systems, accurate beam prediction is essential for reliable high rate transmission while reducing the reliance on exhaustive beam sweeping and training overhead. Multimodal approaches overcome the limited environmental awareness and prediction accuracy of single-modal methods by fusing complementary observations. However, heterogeneous multimodalities are expressed in different coordinate systems, causing spatial misalignment that complicates user identification and degrades beam prediction accuracy. Moreover, they may have different sampling rates and be subject to random delays, yielding asynchronous observations whose temporal misalignment renders cross-modal features inconsistent. Such asynchronous multimodal observations would cause beam prediction failure, however were usually ignored in the existing multimodal beam prediction methods for simplicity.  
To fill this gap, we propose a spatiotemporal alignment and fusion (STAF) framework that predicts the future optimal beam from asynchronous multimodal observations, including vision data captured by a base station camera, position reports fed back by the user, and sparse beam measurements. Specifically, a learnable spatial alignment (LSA) scheme is first introduced to identify the mobile user by projecting its reported positions onto the image plane and associating them to a visual tracklet. 
A novel asynchrony-aware temporal alignment (ATA) scheme is then proposed to map the multimodal features onto a uniform temporal grid via explicitly encoding the distinct offset relative to the nearest grid point into the feature representation.
Finally, a reliability-aware bilinear fusion (RABF) scheme is designed to derive reliability score from unimodal feature quality and temporal offset, and adaptively fuse the weighted modalities via bilinear pooling for robust beam prediction.
To test the effectiveness and accuracy of the proposed STAF beam prediction framework, we further construct a flexible and extendable simulation platform with asynchronous multimodal observations. Simulation results show that the proposed STAF framework consistently outperforms the baselines under various asynchrony degrees, demonstrating its superior performance and robustness to temporal misalignment.
\end{abstract}
\begin{IEEEkeywords}
Asynchronous fusion, spatiotemporal alignment, beam prediction, multimodal sensing, deep learning.
\vspace{-6mm}
\end{IEEEkeywords}
\section{Introduction}
Millimeter-wave (mmWave) communications offer abundant bandwidth to support data-intensive applications, such as high-resolution aerial video streaming and autonomous driving \cite{yi2024beam}. However, transmission in these frequency bands is highly susceptible to propagation loss and blockage, resulting in a significant degradation of the received signal-to-noise ratio (SNR). To overcome these challenges, large-scale antenna arrays are deployed to concentrate the transmit energy into narrow beams directed toward the users \cite{xue2024surveya}. Nevertheless, identifying the optimal beam via exhaustive beam search incurs substantial latency. In high-mobility scenarios, where rapid changes in user position and propagation conditions shorten the beam coherence time, such time-consuming beam sweeping may fail to track the user in time, leading to beam misalignment and thereby reducing the received SNR.  

To circumvent this issue, beam prediction has emerged as a promising paradigm, which proactively infers the optimal beam for future time instants from historical observations, thereby avoiding the latency of beam sweeping and maintaining reliable beam alignment for mobile users (MUs). Conventional beam prediction methods mainly rely on wireless signals. In \cite{li2023machine}, Transformer networks were employed to predict future beams from historical beam measurements. In \cite{lim2021deep}, a long short-term memory (LSTM) network was employed to track the time-varying mmWave channel based on previous channel estimations. In \cite{zhao2024lstm}, historical sub-6 GHz channel state information (CSI) sequences were further leveraged to enable mmWave predictive beam tracking in vehicle-to-infrastructure (V2I) scenarios. Although these methods reduce the beam training overhead, the wireless measurements they rely on can be noisy and provide only a partial and implicit view of the user location and the propagation environment, which can limit the prediction accuracy. 

At high-frequency bands, radio-frequency (RF) signal propagation depends increasingly on the spatial characteristics of the physical environment. In addition, the coverage area of a mmWave BS can substantially overlap with the area observable by a camera mounted at the BS. This has motivated the use of out-of-band sensing modalities, including global positioning system (GPS) trackers \cite{ardiantonugroho2025gpsaided}, RGB cameras \cite{xu2023computer}, and light detection and ranging (LiDAR) \cite{jiang2023lidar}, to enhance the environmental awareness of beam prediction without consuming additional pilot resources. However, every modality captures only part of the environment and suffers from modality-specific impairments, e.g., positioning errors or visual occlusion, making its performance heavily dependent on the scenario. 

Combining complementary observations can give the beam predictor a fuller view of the environment and reduce its reliance on any single modality. For example, GPS coordinates, RGB images, and LiDAR point clouds were fused in \cite{salehi2022deep} through a deep learning architecture, which improved beam selection in vehicular networks. In \cite{zeng2026bev}, camera, LiDAR, radar, and GPS observations were fused in a shared bird's-eye-view (BEV) space for spatially consistent fusion, achieving higher beam prediction accuracy than single-modality baselines. Despite these advances, multimodal beam prediction still faces several critical issues. First, most out-of-band modalities, e.g., RGB images and LiDAR point clouds, carry no in-band information, such as user identity or link state, and therefore cannot distinguish the communication user from multiple detected objects. Second, different modalities are expressed in heterogeneous coordinate systems, e.g., the image plane and the geographic coordinate system, resulting in spatial misalignment. Third, different modalities can be sampled at different sampling rates and subject to random delays, leading to temporal misalignment. Fourth, the reliability of each modality varies across scenarios, so the contribution of each modality should be adaptively adjusted. To address these issues, several studies have proposed methods for user identification, spatial alignment, and adaptive modality weighting. In \cite{charan2024user, li2025outofband}, user identification was achieved by associating visually detected objects with wireless measurements or positions reported by users. For spatial alignment, visual and wireless observations were mapped into a unified coordinate system via feature transformation \cite{zeng2026bev} and camera pose correction \cite{xu2024angle}. In addition, adaptive modality weights were employed to fully exploit complementary features from different modalities \cite{zhang2024integrated, zhang2026multimodal}. However, existing studies on multimodal beam prediction typically assume synchronous sampling across modalities, leaving the fusion of asynchronous multimodal observations largely unexplored.

Asynchronous multimodal fusion has been investigated in other fields, such as multimodal video understanding and irregularly sampled time series analysis. Cross-modal attention was employed to capture the correlations between the elements of unaligned multimodal sequences \cite{liang2021attention, yang2024asynchronous}. The continuous-time dynamics of irregularly sampled sequences were explicitly modeled via learnable time embeddings \cite{shukla2021multitime} and neural ordinary differential equations (ODEs) \cite{vacarubio2024object}, respectively. However, directly applying these techniques to multimodal beam prediction is non-trivial, as the temporal asynchrony across input modalities in wireless systems exhibits unique characteristics. Specifically, this asynchrony arises from three aspects. First, different modalities are sampled at different rates, e.g., cameras typically capture tens of frames per second whereas GPS trackers can update at a significantly lower rate (e.g., 1--10 Hz), resulting in unaligned timestamps and different numbers of observations across modalities. Second, the observations suffer from random delays caused by sensor timing errors and feedback transmission jitter, making them irregularly spaced in time even within a single modality. Third, the observations may be unavailable due to packet loss over the feedback link or sensor failures, leading to missing observations in the corresponding modality. Consequently, the asynchronous modalities yield temporal features at different granularities. When neural sequence models such as LSTM, gated recurrent unit (GRU), and Transformers receive only ordered features without concrete time encodings, the input provides no explicit information to deal with temporal ambiguity and thus limits the prediction performance. Therefore, how to effectively fuse such asynchronous multimodal observations while accounting for their misalignment remains an open challenge.

Moreover, as the cornerstone for designing and evaluating asynchronous multimodal beam prediction algorithms, a simulation platform that allows flexibly configuring the sampling rate of each modality and emulating random delay perturbations is indispensable, whereas existing multimodal sensing-communication datasets \cite{alkhateeb2023deepsense, cheng2023m3sc, cheng2025synthsom, mao2026multimodal, zhou2026lambda} collect all modalities synchronously at a fixed frame rate, which cannot meet this requirement. 

Motivated by these challenges, we investigate how to effectively exploit asynchronous multimodal observations for beam prediction in mmWave communication systems. The main contributions of this work are summarized as follows:
\begin{itemize}
    \item We formulate the asynchronous multimodal beam prediction problem, which exploits three readily available modalities, i.e., RGB images captured by a camera at the base station (BS), the GPS positions fed back by the MU, and sparse beam measurements obtained from only a few beam sweeps. Each modality yields a sequence of observations sampled at its own sampling rate and subject to random delays, such that the observations are irregularly spaced within each modality and unaligned across modalities. Since this formulation does not assume the type of observations, it can be easily extended to other modalities such as LiDAR and radar. 
    \item We propose a novel spatiotemporal alignment and fusion (STAF) framework for asynchronous multimodal beam prediction, in which the asynchronous observations are first aligned in both the space and time domains. Specifically, a learnable spatial alignment (LSA) scheme projects the reported position of the MU onto the image plane via a learnable affine transformation and associates it with the visually detected tracklets, thereby identifying the MU. Then, an asynchrony-aware temporal alignment (ATA) scheme maps the multi-rate and irregularly timestamped features onto a uniform temporal grid via a learnable offset embedding, such that the temporal misalignment of each observation is explicitly accounted for.
    \item We design a reliability-aware bilinear fusion (RABF) scheme in the STAF framework, together with a GRU-based beam predictor to fully exploit the complementary information of the spatiotemporally aligned modalities. Specifically, the fusion scheme adaptively weights each modality according to a reliability score derived from its feature quality and temporal offset, and the pairwise cross-modal interactions are captured via bilinear pooling at a low computational cost. Based on the fused feature sequence, a history GRU encodes the temporal dynamics of the MU, and a future GRU decoder infers the optimal beams.
    \item We develop the first high-fidelity simulation platform dedicated to asynchronous multimodal beam prediction. Specifically, the platform first generates synchronized observations for all modalities on a fine-grained base timeline. It then configures modality-specific sampling rates to downsample frames at designated intervals and simulates random latency by applying temporal shifts, such that asynchronous observation sequences are obtained without interpolating or holding data. Extensive simulations on this platform validate that, across varying asynchrony degrees, STAF achieves an average Top-1 beam prediction accuracy of 74\% with a fluctuation within 3.3\%, outperforming conventional methods without asynchrony design by 5--22 percentage points.
\end{itemize}

The remainder of this paper is organized as follows. Section II introduces the system model and formulates the asynchronous multimodal beam prediction problem. Section III presents the proposed STAF framework. Section IV provides the simulation setup, numerical results, and detailed discussions. Finally, Section V concludes this paper.


\section{System Model and Problem Formulation}
\label{sec:system_model}
\subsection{System Model}
\label{subsec:system_model}
We consider a mmWave BS that serves a MU. The BS is equipped with an $N_a$-element Uniform Linear Array (ULA) and an RGB camera. The MU is equipped with an omnidirectional single antenna and a GPS tracker. The BS employs a predefined discrete Fourier transform (DFT) codebook $\mathcal{W}=\{\mathbf{f}_1,\ldots,\mathbf{f}_K\}$ of $K=|\mathcal{W}|$ beams, where $\mathbf{f}_k\in\mathbb{C}^{N_a\times1}$ denotes the $k$-th analog beamformer. At time $t$, when the BS transmits with the $k$-th beam in the downlink, the received signal at the MU, denoted by $y(t)$, can be expressed as
\begin{equation}\label{eq1}
    y(t) = \mathbf{h}^{H}(t)\,\mathbf{f}_k(t)\,s(t) + n(t),
\end{equation}
\noindent where $\mathbf{h}(t)\in\mathbb{C}^{N_a\times1}$ represents the channel vector between the BS and the MU at time $t$, $(\cdot)^{H}$ denotes the conjugate transpose, $s(t)$ denotes the transmitted symbol subject to the power constraint $\mathbb{E}\{|s(t)|^2\}=1$, and $n(t)\sim\mathcal{CN}(0,\sigma^2)$ is the additive white Gaussian noise (AWGN).

According to the Saleh-Valenzuela channel model \cite{heath2016overview}, the channel vector $\mathbf{h}(t)$ can be expressed as
\begin{equation}\label{eq2}
    \mathbf{h}(t)=\sqrt{\frac{1}{L}} \sum_{l=1}^{L} \alpha_l(t)\, \mathbf{a}\big(\theta_l(t)\big),
\end{equation}
\noindent where $L$ denotes the number of paths, and $\alpha_l(t)$ and $\theta_l(t)$ represent the complex channel gain and the angle-of-departure (AoD) of the $l$-th path, respectively. The array steering vector in \eqref{eq2} is defined as
\begin{equation}\label{eq3}
    \mathbf{a}(\theta)=\left[1, e^{j 2\pi \frac{d_a}{\lambda_a} \cos\theta}, \cdots, e^{j2\pi(N_{a}-1) \frac{d_a}{\lambda_a} \cos\theta}\right]^{T},
\end{equation}
\noindent where $(\cdot)^{T}$ denotes the transpose, $d_a$ is the distance between adjacent antennas and $\lambda_a$ is the carrier wavelength.

\subsection{Problem Formulation}
\label{subsec:observation_model}
Our objective is to proactively configure the beam of the BS for a future time instant $t+T_{f}$ based on the observations available at the current time $t$. When the BS transmits with the $k$-th beam at time $t+T_{f}$, the achievable rate of the MU is given by
\begin{equation}\label{eq:rate}
    R_k(t+T_{f}) = \log_2\!\left(1+\frac{\left|\mathbf{h}^{H}(t+T_{f})\,\mathbf{f}_k(t+T_{f})\right|^2}{\sigma^2}\right).
\end{equation}
Accordingly, the optimal beam is the one that maximizes the achievable rate, which is equivalent to maximizing the beamforming gain, i.e.,
\begin{equation}\label{eq:opt_beam}
    k^{\star}(t+T_{f}) = \mathop{\arg\max}_{k\in\{1,\ldots,K\}} \left|\mathbf{h}^{H}(t+T_{f})\,\mathbf{f}_k(t+T_{f})\right|^2,
\end{equation}
\noindent where $k^{\star}$ represents the optimal beam index.

Conventionally, the optimal beam is identified by exhaustive beam sweeping over all $K$ beams and then used for the subsequent transmission. However, the sweeping latency grows with $K$, such that the beam selected from a large codebook may already be outdated for a MU. Since the AoDs of the propagation paths depend on the MU's position relative to the BS and on the geometry of the surrounding environment, the multimodal observations collected at the BS provide side information from which the optimal beam can be inferred in advance, thereby avoiding periodic beam sweeping over the whole codebook. Specifically, the RGB images and GPS positions capture the MU location and the surrounding environment, which provide a geometric prior on the optimal beam. However, such out-of-band observations cannot fully reflect the actual propagation conditions. The sparse beam measurements complement them by providing the received power of a subset of beams on the current link, which helps refine the geometric prior.

We therefore consider three modalities at the BS, denoted by $\mathcal{M}=\{\mathrm{rgb},\mathrm{xyz},\mathrm{bm}\}$, namely RGB images, MU positions, and sparse beam measurements, respectively\footnote{The proposed model can be readily extended to any other sensing modality by adding it to $\mathcal{M}$.}. Each modality $m\in\mathcal{M}$ is sampled at its own rate $f_m$, i.e., with the sampling interval $T_m=1/f_m$, and its sampling instants can be randomly delayed due to modality-dependent sensor triggering, data processing, and feedback jitter. Thus, unlike a synchronously sampled system, the timestamps of observations are irregularly spaced within each modality and unaligned across modalities. Specifically, the $i$-th observation timestamp of modality $m$ is modeled as
\begin{equation}\label{eq:timestamp}
    \tau_{m,i}=\bar{\tau}_{m,1}+(i-1)T_m+\delta_{m,i},
\end{equation}
where $\bar{\tau}_{m,1}$ is the timestamp of the first observation and $\delta_{m,i}\ge 0$ represents the random delay perturbation. Due to disparate sampling rates and independent random delays, for any two modalities $m\neq m'$, the temporal offset between their observations nearest to a given reference instant,
\begin{equation}\label{eq:cross_offset}
    \tau_{m,i}-\tau_{m',j}=\bar{\tau}_{m,1}-\bar{\tau}_{m',1}+(i-1)T_m-(j-1)T_{m'}+\delta_{m,i}-\delta_{m',j}
\end{equation}
is generally nonzero. Consequently, at the prediction time $t$, the observations of modality $m$ available at the BS within a history window of length $T_{h}$ form an asynchronous observation sequence
\begin{equation}\label{eq:event_stream}
    \mathcal{E}_{m}(t;T_h) = \left\{ \left(\mathbf{x}_{m,i},\tau_{m,i}\right)
\right\}_{i=1}^{N_m(t)}, \qquad \tau_{m,i}\in[t-T_{h},t],
\end{equation}
\noindent where $\mathbf{x}_{m,i}$ is the $i$-th observation of modality $m$, and $N_m(t)$ is the number of observations of modality $m$ within the history window. Finally, we adopt neural networks to infer $k^{\star}(t+T_{f})$ from the asynchronous multimodal observations $\{\mathcal{E}_m(t;T_h)\}_{m\in\mathcal{M}}$, which can be described by a mapping function $\Phi_{\Theta}$ parameterized by $\Theta$, i.e.,
\begin{equation}\label{eq:mapping}
    \Phi_{\Theta}:\ \left\{\mathcal{E}_{\mathrm{rgb}}(t;T_h),\,\mathcal{E}_{\mathrm{xyz}}(t;T_h),\,\mathcal{E}_{\mathrm{bm}}(t;T_h)\right\} \rightarrow k^{\star}(t+T_{f}).
\end{equation}

Different from existing multimodal beam prediction schemes, whose inputs are synchronously sampled sequences, the input of $\Phi_{\Theta}$ in \eqref{eq:mapping} consists of asynchronous sequences with a modality-dependent number of observations $N_m(t)$, featuring irregular and unaligned timestamps $\tau_{m,i}$. Moreover, the observations of different modalities are expressed in heterogeneous coordinate systems, e.g., visual observations are defined on the image plane, whereas positional observations are given in the geographic coordinate system. As a result, $\Phi_{\Theta}$ cannot be realized by simply stacking the multimodal observations into a fixed-size tensor due to the varying $N_m(t)$. In addition, it must establish both the spatial correspondence and the temporal alignment across modalities from the irregular and unaligned timestamps. In the following section, we first present the proposed STAF framework for robust asynchronous multimodal beam prediction.

\section{Multimodal Beam Prediction via STAF}
\label{sec:staf}
\begin{figure*}[t]
    \centering
    \includegraphics[width=\textwidth]{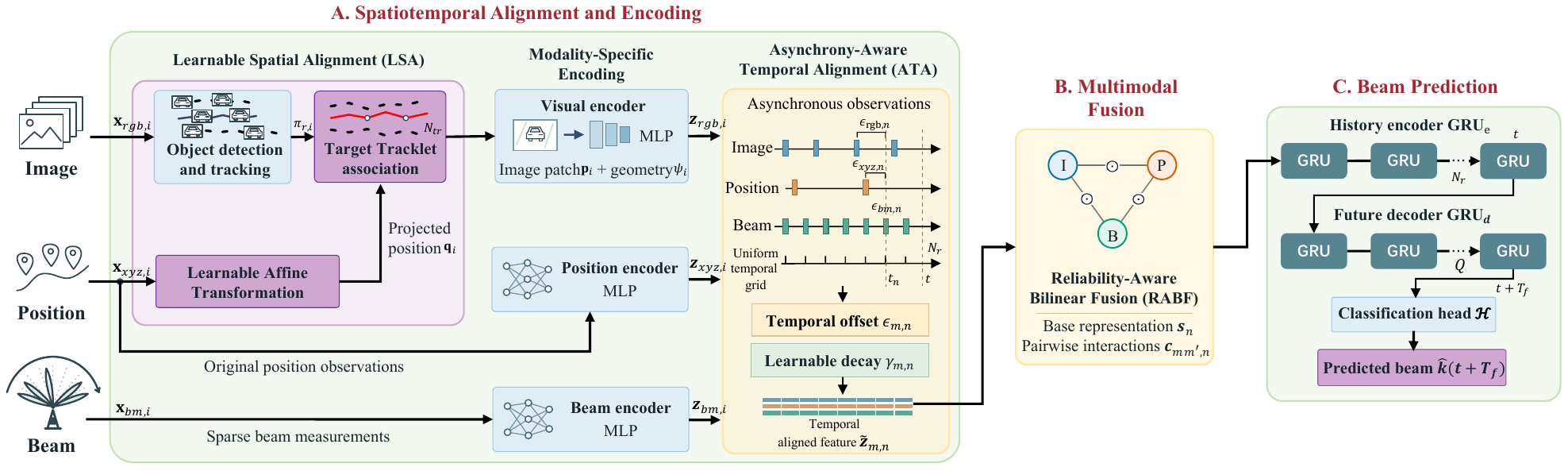}
    \caption{Overall architecture of the proposed STAF framework, which consists of the spatiotemporal alignment and encoding module with the LSA scheme, modality-specific encoders, and the ATA scheme, the multimodal fusion module based on the RABF method, and the beam prediction module.}
    \label{fig:framework}
\end{figure*}

In this section, we introduce the proposed STAF framework. As shown in Fig.~\ref{fig:framework}, the STAF comprises three cascaded modules, i.e., the spatiotemporal alignment and encoding module, the multimodal fusion module, and the beam prediction module. The spatiotemporal alignment and encoding module first identifies the MU in the image plane via the LSA scheme, which associates positional observations with visual tracklets. Modality-specific encoders then encode each observation into a feature while retaining its native timestamps, and the ATA scheme aligns these irregularly timestamped features to a uniform temporal grid via offset-aware decay and embedding. Subsequently, the multimodal fusion module integrates the spatiotemporally aligned features through a reliability-aware bilinear interaction scheme. Finally, the beam prediction module encodes the fused spatiotemporal feature sequence and predicts the optimal beams for the MU.

\subsection{Spatiotemporal Alignment and Encoding Module}
\label{subsec:alignment_encoding}
The three heterogeneous modalities differ substantially in data structure, dimensionality, and coordinate systems. To resolve both spatial and temporal misalignment, this module first establishes cross-modal spatial correspondence via an LSA scheme, then extracts modality-specific features while retaining their native timestamps, and finally aligns these irregularly timestamped features onto a uniform temporal grid via an ATA scheme.

\subsubsection{Learnable Spatial Alignment}
\label{subsubsec:lsa}
An RGB image generally contains multiple mobile objects, and the MU cannot be distinguished among them from the image alone \cite{charan2024user}. The positional observations of the MU can resolve this ambiguity, but they are given in the geographic coordinate system rather than on the image plane. LSA therefore projects the positional observations onto the image plane and associates the projected trajectory with candidate visual tracklets. This process consists of the following three steps.

\emph{Multi-Object Detection and Tracking:} For the $i$-th image frame $\mathbf{x}_{\mathrm{rgb},i}\in\mathbb{R}^{3\times H \times W}$, where $H$ and $W$ denote the height and width of the image, respectively, an object detector, e.g., the You Only Look
Once v5 (YOLOv5), first outputs $C_i$ candidate bounding boxes $\{\mathbf{b}_{i,c}\}_{c=1}^{C_i}$, where $\mathbf{b}_{i,c} = (x, y, w, h)$ denotes the center coordinates $(x, y)$ and size $(w, h)$ of the $c$-th detected object. A multi-object tracker then links the detections across the $N_{\mathrm{rgb}}(t)$ frames into $N_{\text{tr}}$ candidate tracklets. The tracker solves a data association problem that minimizes the total frame-to-frame association cost:

\begin{equation}
\min_{\{\pi_{r,i}\}} \sum_{r=1}^{N_{\text{tr}}} \sum_{i=2}^{N_{\mathrm{rgb}}(t)} d_{\text{track}}\!\left(\mathbf{b}_{i,\pi_{r,i}},\, \mathbf{b}_{i-1,\pi_{r,i-1}}\right),
\end{equation}
\noindent where $\pi_{r,i} \in \{1,\ldots,C_i,\varnothing\}$ denotes the index of the bounding
box assigned to the $r$-th tracklet in the $i$-th frame, and $\pi_{r,i}=\varnothing$ if the tracklet is missing in that frame. The association cost $d_{\text{track}}(\cdot,\cdot)$ is computed as
\begin{equation}
\begin{aligned}
d_{\text{track}}(\mathbf{b}_i,\mathbf{b}_{i-1}) =
  {}& \big\|(x, y)_i-(x, y)_{i-1}\big\|^2 \\
  &+\lambda_s\big\|(w,h)_i-(w,h)_{i-1}\big\|^2,
\end{aligned}
\end{equation}
\noindent where $\lambda_s > 0$ is a weighting factor for the size-consistency term. 

\emph{Learnable Affine Transformation:} The exact mapping from the ground plane to the image plane is a perspective projection determined by the intrinsic and extrinsic parameters of the camera, which requires dedicated calibration. Since the BS camera is fixed, this mapping remains constant and can be approximated by an affine transformation learned from data \cite{jaderberg2015spatial}. Specifically, the $i$-th positional observation $\mathbf{x}_{\mathrm{xyz},i}=[x_i,y_i,z_i]^{T}$ is projected onto the image plane as
\begin{equation}\label{eq:affine}
    \mathbf{q}_i=\left(\mathbf{A}_0+\Delta\mathbf{A}\right)\left[\mathbf{x}_{\mathrm{xyz},i}^{T},1\right]^{T}\in\mathbb{R}^{2},
\end{equation}
\noindent where $\mathbf{A}_0\in\mathbb{R}^{2\times4}$ is a fixed affine matrix with $[\mathbf{A}_0]_{i, j}=\mathbbm{1}[i=j]$, and $\Delta\mathbf{A}\in\mathbb{R}^{2\times4}$ is a learnable residual initialized to zero. Since $\Delta\mathbf{A}$ is optimized via end-to-end training, the projection adapts to the camera parameters without explicit calibration.

\emph{Target Tracklet Association:} 
Positional observations and RGB frames are captured asynchronously, so we pair each positional observation with its temporally nearest RGB frame for spatial association. Specifically, positional observation $i$ is paired with image frame $j(i)=\arg\min_{j}|\tau_{\mathrm{rgb},j}-\tau_{\mathrm{xyz},i}|$, and we assume that the MU’s image-plane displacement over the resulting time gap is small relative to its bounding-box dimensions. Assuming that the candidate bounding box $c$ corresponds to the MU, we model the discrepancy between its center $[\mathbf{b}_{j(i),c}]_{1:2}$ and the image-plane projection $\mathbf{q}_i$ of positional observation $i$ as a zero-mean Gaussian with covariance $\bm{\Sigma}_{i,c}$. The matching cost is then defined as a Gaussian negative log-likelihood
\begin{equation}\label{eq:match_cost}
    d_{i,c}=\left\|\bm{\Sigma}_{i,c}^{-1/2}\left([\mathbf{b}_{j(i),c}]_{1:2}-\mathbf{q}_i\right)\right\|_2^2+\log\det\left(\bm{\Sigma}_{i,c}\right),
\end{equation}
\noindent where $\bm{\Sigma}_{i,c}=\mathrm{diag}\left(\left(\rho[\mathbf{b}_{j(i),c}]_{3:4}\right)^2\right)$ is the covariance matrix, with $[\mathbf{b}_{j(i),c}]_{3:4}$ being the box's width and height, and $\rho>0$ is a learnable scale factor. The size-dependent covariance $\bm{\Sigma}_{i,c}$ accounts for the perspective effect in the first term, i.e., objects farther from the camera occupy fewer pixels, so their smaller bounding boxes yield a stricter matching criterion. The $\log\det (\cdot)$ term penalizes large covariances, so that large boxes cannot attain a low cost merely by inflating the tolerance.

Nevertheless, associating the MU with a candidate in a single frame is fragile due to positioning errors and visual occlusions. Therefore, the matching evidence is accumulated along each tracklet over all positional observations in the history window, yielding the matching score
\begin{equation}\label{eq:track_score}
    s_r=-\frac{1}{N_{\mathrm{xyz}}(t)}\sum_{i=1}^{N_{\mathrm{xyz}}(t)}\tilde{d}_{r,i},
\end{equation}
\noindent where $\tilde{d}_{r,i}=d_{i,\pi_{r,j(i)}}$ is the matching cost between positional observation $i$ and the $r$-th visually detected tracklet in frame $j(i)$. The tracklet with the highest score is associated with the MU. 

Since the $\arg\max$ operation is non-differentiable, we adopt the straight-through estimator to obtain the selection weights $\mathbf{w}=[w_1,\ldots,w_{N_{\mathrm{tr}}}]^{T}$ during training, i.e.,
\begin{equation}\label{eq:st_weight}
    \mathbf{w}=\mathbf{w}^{h}+\mathbf{w}^{s}-\mathrm{sg}\!\left(\mathbf{w}^{s}\right),
\end{equation}
\noindent where $\mathbf{w}^{h}=\mathrm{onehot}(\arg\max_r s_r)$ is the discrete one-hot selection, $\mathbf{w}^{s}=\mathrm{softmax}(\mathbf{s})$ is its differentiable surrogate with $\mathbf{s}=[s_1,\ldots,s_{N_{\mathrm{tr}}}]^{T}$, and $\mathrm{sg}(\cdot)$ denotes the stop-gradient operator. In this way, the forward pass selects a single tracklet, while the backward pass uses the soft weights as a differentiable surrogate to update the parameters of the network.

\begin{figure*}[t]
    \centering
    \includegraphics[width=\textwidth]{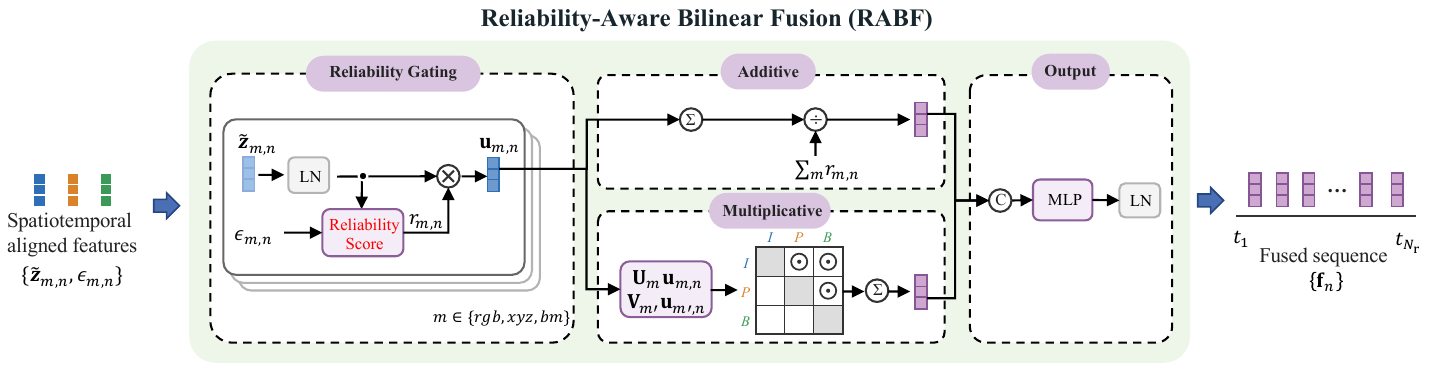}
    \caption{Illustration of the proposed RABF scheme, which weights each temporally aligned modality feature by its learned reliability score, models pairwise cross-modal dependencies through bilinear interactions, and projects the unimodal contributions and pairwise interactions into the fused feature sequence.}
    \label{fig:fusion}
\end{figure*}

\subsubsection{Modality-Specific Encoding}
\label{subsubsec:encoding}
After the MU's visual tracklet is identified, all modalities provide MU-specific observations. We refer to each timestamped observation $(\mathbf{x}_{m,i},\tau_{m,i})$ in $\mathcal{E}_m(t;T_h)$ as an event, from which a modality-specific encoder extracts an event feature while retaining its native timestamp for the subsequent temporal alignment.

\emph{Visual Encoding:} With the selection weights $\mathbf{w}$ in \eqref{eq:st_weight}, the image patch and the geometric descriptor of the MU in the $i$-th frame are obtained as
\begin{equation}\label{eq:rgb_select}
    \mathbf{p}_{i}=\sum_{r=1}^{N_{\mathrm{tr}}}w_r\,\mathbf{p}_{i,\pi_{r,i}},\quad
    \bm{\psi}_{i}=\sum_{r=1}^{N_{\mathrm{tr}}}w_r\,\bm{\psi}_{r,i},
\end{equation}
\noindent where $\mathbf{p}_{i,c}\in\mathbb{R}^{3\times H_{c}\times W_{c}}$ is a fixed-size patch cropped from $\mathbf{x}_{\mathrm{rgb},i}$ and centered on the bounding box $\mathbf{b}_{i,c}$, and $\bm{\psi}_{r,i}=[\mathbf{b}_{i,\pi_{r,i}};\,\Delta^{(1)}_{r,i};\,\Delta^{(2)}_{r,i}]\in\mathbb{R}^{8}$ characterizes the motion of the $r$-th tracklet, with $\Delta^{(1)}_{r,i},\Delta^{(2)}_{r,i}\in\mathbb{R}^{2}$ being the first- and second-order differences of the box center along the tracklet. Since $\mathbf{w}$ is one-hot in the forward pass, \eqref{eq:rgb_select} simply extracts the patch and descriptor of the MU tracklet. During backpropagation, gradients flow through the soft selection weights to the matching scores. The visual feature of the MU is then given by
\begin{equation}\label{eq:visual_feat}
  \mathbf{z}_{\mathrm{rgb},i}=\nu_i\,\mathrm{MLP}\!\left(\left[\mathrm{CNN}\big(\mathbf{p}_{i}\big);\,\bm{\psi}_{i}\right]\right)\in\mathbb{R}^{D},
\end{equation}
\noindent where the lightweight convolutional neural network (CNN) jointly captures the appearance of the MU and the fine-grained features of its surroundings, $\mathrm{MLP}(\cdot)$ denotes a multilayer perceptron (MLP) and $\nu_i=\sum_{r}w_r\mathbbm{1}[\pi_{r,i}\neq\varnothing]$ zeroes out the frames in which the MU is not detected.

\emph{Positional Encoding:} The $i$-th positional observation $\mathbf{x}_{\mathrm{xyz},i}=[x_i,y_i,z_i]^{T}$ captures the 3D position of the MU in the geographic coordinate system. It is subsequently encoded by an MLP into a high-dimensional feature, which is written as $\mathbf{z}_{\mathrm{xyz},i}=\mathrm{MLP}(\mathbf{x}_{\mathrm{xyz},i})\in\mathbb{R}^{D}$.

\emph{Beam Measurement Encoding:} To provide in-band beam measurements that complement the out-of-band sensing modalities, the BS performs a sparse beam sweeping over $P\ll K$ uniformly spaced beams selected from the codebook $\mathcal{W}$, i.e., $\{\mathbf{f}_{k_p}\}_{p=1}^{P}$ with $k_p=(p-1)K/P+1$. The received powers are measured at the MU and fed back to the BS, so that the $i$-th beam measurement vector is given by
\begin{equation}\label{eq:channel_feat}
    \mathbf{x}_{\mathrm{bm},i}=\left[10\log_{10}|y_{i,1}|^2,\,\ldots,\,10\log_{10}|y_{i,P}|^2\right]^{T}\in\mathbb{R}^{P},
\end{equation}
\noindent where $y_{i,p}$ denotes the received signal in \eqref{eq1} when the BS transmits with the beam $\mathbf{f}_{k_p}$ at $\tau_{\mathrm{bm},i}$. Then the beam measurement vector is encoded by an $\mathrm{MLP}(\cdot)$ into a high-dimensional feature $\mathbf{z}_{\mathrm{bm},i}=\mathrm{MLP}(\mathbf{x}_{\mathrm{bm},i})\in\mathbb{R}^{D}$.

\subsubsection{Asynchrony-Aware Temporal Alignment}
\label{subsubsec:ata}
After modality-specific encoding, each modality $m$ is represented by a set of $N_m(t)$ event features $\{(\mathbf{z}_{m,i},\tau_{m,i})\}_{i=1}^{N_m(t)}$. To enable efficient asynchronous multimodal fusion, ATA aligns these features onto a uniform temporal grid within the history window, which consists of $N_{r}$\footnote{In this paper, the reference instants are assumed to coincide with the reporting instants of the sparse beam measurements, i.e., $T_{h}/(N_{r}-1)=T_{\mathrm{bm}}$.} reference instants, i.e., $t_n=t-T_{h}+(n-1)T_{h}/(N_{r}-1)$, $n=1,\ldots,N_{r}$. Since all observations within the history window are available at the prediction instant $t$, for each modality $m$ and each reference instant $t_n$, we retrieve the observation with the timestamp nearest to $t_n$, i.e.,
\begin{equation}\label{eq:nearest}
    i^{\star}_{m,n} = \mathop{\arg\min}_{i\in\{1,\ldots,N_m(t)\}} \left|\tau_{m,i} - t_n\right|.
\end{equation}
\noindent The retrieved observation is generally not captured exactly at $t_n$, and the residual misalignment is characterized by the signed temporal offset
\begin{equation}\label{eq:offset}
    \epsilon_{m,n}=\frac{\tau_{m,i^{\star}_{m,n}}-t_n}{T_{h}}\in[-1,1],
\end{equation}
\noindent where $\epsilon_{m,n}<0$ and $\epsilon_{m,n}>0$ indicate that the observation is captured before and after $t_n$, respectively. The magnitude $|\epsilon_{m,n}|$ reflects how much the observed MU state may deviate from that at $t_n$, while the sign indicates whether the observation lags behind or leads the reference instant. Both are informative for interpreting the retrieved feature, and hence ATA makes the aligned feature aware of the asynchrony by encoding $\epsilon_{m,n}$ into it. Specifically, a modality-specific decay factor is first formulated as
\begin{equation}\label{eq:decay}
    \bm{\gamma}_{m,n}=\exp\!\left(-\max\left\{\mathbf{0},\,\mathbf{a}_m|\epsilon_{m,n}|+\mathbf{b}_m\right\}\right)\in (0,1]^{D},
\end{equation}
\noindent where $\mathbf{a}_m,\mathbf{b}_m\in\mathbb{R}^{D}$ are learnable parameters, and $\exp(\cdot)$ and $\max\{\cdot\}$ are applied element-wise. The asynchrony-aware aligned feature of modality $m$ at $t_n$ is then given by
\begin{equation}\label{eq:ata}
    \tilde{\mathbf{z}}_{m,n}=\bm{\gamma}_{m,n}\odot\mathbf{z}_{m,i^{\star}_{m,n}}+\bm{\phi}(\epsilon_{m,n}),
\end{equation}
\noindent where $\odot$ denotes the Hadamard product, and $\bm{\phi}(\cdot)$ linearly embeds the signed temporal offset into the feature space. On the one hand, since $\mathbf{a}_m$ and $\mathbf{b}_m$ are specific to each modality and each feature dimension, the decay factor learns how fast each type of information loses its validity as the temporal offset grows. For example, features describing the slowly varying geometry can be retained over a large offset, whereas those sensitive to the instantaneous MU state are quickly attenuated. On the other hand, the offset embedding informs the subsequent modules of where the retrieved observation is located relative to the reference instant, so that the residual misalignment can be compensated for. As a result, each modality feature is aligned to a fixed-length sequence $\{\tilde{\mathbf{z}}_{m,n}\}_{n=1}^{N_{r}}$ on the uniform temporal grid, regardless of its number of observations $N_m(t)$ and their irregular timestamps.

\subsection{Multimodal Fusion Module}
\label{subsec:fusion}
The multiple modalities offer complementary information for beam prediction, but their reliability varies with environmental conditions. Sparse beam sweeping provides direct but noisy measurements of only a few beams. GPS positioning offers explicit geometric cues of the MU but suffers from large errors in obstructed urban environments. Visual features capture rich environmental context but degrade in rain, fog, or low-light scenarios. Treating all modalities equally can therefore allow unreliable observations to impair the fused representation.

To account for this varying reliability, we propose a RABF scheme, as illustrated in Fig.~\ref{fig:fusion}, that combines additive unimodal contributions with multiplicative cross-modal interactions. Each modality is weighted by a learned reliability score based on its feature quality and temporal offset. Specifically, the reliability score \(r_{m,n}\in(0,1)\) for modality \(m\) at reference time \(t_n\) is computed as 
\begin{equation}\label{eq:reliability}
    r_{m,n}=\sigma\!\left(\mathbf{v}_m^{T}\mathrm{LN}(\tilde{\mathbf{z}}_{m,n})+\alpha_m|\epsilon_{m,n}|+\beta_m\right),
\end{equation}
\noindent where $\mathrm{LN}(\cdot)$ denotes layer normalization, $\mathbf{v}_m\in\mathbb{R}^{D}$, $\alpha_m,\beta_m\in\mathbb{R}$ are learnable parameters, and $\sigma(\cdot)$ is the sigmoid function. The score acts as a soft gate to obtain the reliability-weighted feature
\begin{equation}\label{eq:fusion_input}
    \mathbf{u}_{m,n}=r_{m,n}\mathrm{LN}(\tilde{\mathbf{z}}_{m,n}).
\end{equation} 

The additive branch aggregates the predictive information carried by individual modalities, allowing unimodal evidence to contribute directly to beam prediction even when cross-modal interactions are weak. The base representation is obtained as the reliability-weighted mean, i.e., 
\begin{equation}\label{eq:base}
    \mathbf{s}_n=\frac{\sum_{m\in\mathcal{M}}\mathbf{u}_{m,n}}{\sum_{m\in\mathcal{M}}r_{m,n}}.
\end{equation}

While the additive branch summarizes individual modality contributions, the usefulness of one modality can also depend on the information provided by another. We therefore complement the base representation with a multiplicative branch that explicitly models pairwise cross-modal dependencies. For each modality pair \((m,m')\), RABF linearly projects the two features into a shared interaction space and computes their element-wise product:
\begin{equation}\label{eq:bilinear}
    \mathbf{c}_{mm',n}=\left(\mathbf{U}_{m}\mathbf{u}_{m,n}\right)\odot\left(\mathbf{V}_{m'}\mathbf{u}_{m',n}\right)\in\mathbb{R}^{D},
\end{equation}
\noindent where $\mathbf{U}_{m},\mathbf{V}_{m'}\in\mathbb{R}^{D\times D}$ are learnable projection matrices. Each component of \(\mathbf{c}_{mm',n}\) is thereby a bilinear form of the two features, i.e., \([\mathbf{c}_{mm',n}]_d=\mathbf{u}_{m,n}^{T}[\mathbf{U}_{m}]_{d,:}^{T}[\mathbf{V}_{m'}]_{d,:}\,\mathbf{u}_{m',n}\), where \([\mathbf{\cdot}]_{d,:}\) denotes the \(d\)-th row of the matrix. Hence, \eqref{eq:bilinear} performs bilinear pooling of the two features~\cite{kim2017hadamard}, which couples every pair of their feature dimensions multiplicatively and allows the response of one modality to modulate that of the other.

Finally, we sum the RGB--position, RGB--beam, and position--beam interaction vectors and concatenate the result with the additive base representation. An  $\mathrm{MLP}(\cdot)$  followed by layer normalization combines the unimodal contributions and pairwise interactions into the final fused feature:
\begin{equation}\label{eq:fused}
    \mathbf{f}_n=\mathrm{LN}\!\left(\mathrm{MLP}\!\left(\left[\mathbf{s}_n;\,\sum_{m<m'}\mathbf{c}_{mm',n}\right]\right)\right)\in\mathbb{R}^{2D}.
\end{equation}

\subsection{Beam Prediction Module}
\label{subsec:prediction}
This module aims to determine the optimal beam at the future time instant $t+T_f$. So far, the multimodal observations have been aligned on the uniform temporal grid and fused into the sequence $\{\mathbf{f}_n\}_{n=1}^{N_{r}}$, whose elements are equally spaced in time, so that the temporal evolution of the MU state can be captured by a recurrent model. A history $\mathrm{GRU}_{e}$ is therefore adopted to extract the temporal features of the fused sequence, i.e.,
\begin{equation}\label{eq:hist_gru}
    \mathbf{h}^{e}_n=\mathrm{GRU}_{e}\!\left(\mathbf{f}_n,\mathbf{h}^{e}_{n-1}\right),\quad n=1,\ldots,N_{r},
\end{equation}
\noindent with $\mathbf{h}^{e}_0=\mathbf{0}$. The final hidden state $\mathbf{h}^{e}_{N_{r}}$, which summarizes the spatiotemporally aligned multimodal history, serves as both the initial state and the input at each step of a future decoder $\mathrm{GRU}_{d}$, i.e.,
\begin{equation}\label{eq:dec_gru}
    \mathbf{h}^{d}_q=\mathrm{GRU}_{d}\!\left(\mathbf{h}^{e}_{N_{r}},\mathbf{h}^{d}_{q-1}\right),\quad q=1,\ldots,Q,
\end{equation}
\noindent with $\mathbf{h}^{d}_0=\mathbf{h}^{e}_{N_{r}}$ and $Q=T_f/T_{\mathrm{bm}}$. Each state $\mathbf{h}^{d}_q$ is mapped to a probability distribution over the $K$ beams in the codebook by a classification head $\mathcal{H}(\cdot)$, i.e.,
\begin{equation}\label{eq:beam_prob}
    \hat{\mathbf{y}}_q=\mathrm{softmax}\!\left(\mathcal{H}\big(\mathbf{h}^{d}_q\big)\right)\in[0,1]^{K}.
\end{equation}
\noindent The predicted beam at $t+T_f$ is then selected as $\hat{k}(t+T_f)=\arg\max_{k}[\hat{\mathbf{y}}_Q]_k$.

\subsection{Loss Function}
\label{subsec:loss}
The STAF framework is trained end-to-end with the loss function
\begin{equation}\label{eq:loss}
    \mathcal{L}=-\frac{1}{Q}\sum_{q=1}^{Q}\log\,[\hat{\mathbf{y}}_q]_{k^{\star}(t+qT_{\mathrm{bm}})}+\lambda\,\mathcal{L}_{\mathrm{assoc}},
\end{equation}
\noindent where the first term is the cross-entropy loss for beam prediction, $\lambda$ is a weighting coefficient, and $\mathcal{L}_{\mathrm{assoc}}$ is an auxiliary association loss that accelerates the learning of the affine transformation in LSA by supervising the candidate matching in \eqref{eq:match_cost}, i.e.,
\begin{equation}\label{eq:loss_assoc}
    \mathcal{L}_{\mathrm{assoc}}=-\frac{1}{N_{\mathrm{xyz}}(t)}\sum_{i=1}^{N_{\mathrm{xyz}}(t)}\log\frac{\exp\left(-d_{i,c^{\star}_i}\right)}{\sum_{c=1}^{C_{j(i)}}\exp\left(-d_{i,c}\right)},
\end{equation}
\noindent where $c^{\star}_i$ is the index of the bounding box that corresponds to the MU in frame $j(i)$. Note that $c^{\star}_i$ is obtained from the ground-truth identity of the MU and is only required during training. 

\section{Simulation Results}
\label{sec:simulation}
\subsection{Simulation Setup}
\label{subsec:sim_setup}
To evaluate the proposed STAF framework, we develop a high-fidelity simulation platform dedicated to asynchronous multimodal sensing-communication, which is built upon the co-simulation of the traffic simulator SUMO~\cite{SUMO_software}, the visual rendering simulator CARLA~\cite{CARLA_software}, and the ray-tracing-based channel simulator Wireless InSite~\cite{WI_software}. The simulation platform first synchronously collects multimodal data on a fine-grained base timeline, and then synthesizes an asynchronous observation sequence for each modality by downsampling frames at modality-specific intervals and introducing random temporal offsets to emulate latency. Consequently, the asynchrony of multimodal observations is explicitly controlled by the sampling interval $T_m$ and the maximum delay perturbation $\bar{\delta}_m$ of each modality, which are further summarized by the asynchrony degree and the delay perturbation ratio defined in Section~\ref{subsec:eval_metrics}, enabling systematic evaluation of asynchronous fusion algorithms under diverse sampling rate and delay settings.

\begin{figure}[!t]
    \centering
    \subfloat[\label{fig:sim_env_carla}The 3D model of the scenario in CARLA.]{\hspace{1mm}
  \includegraphics[width=0.45\linewidth]{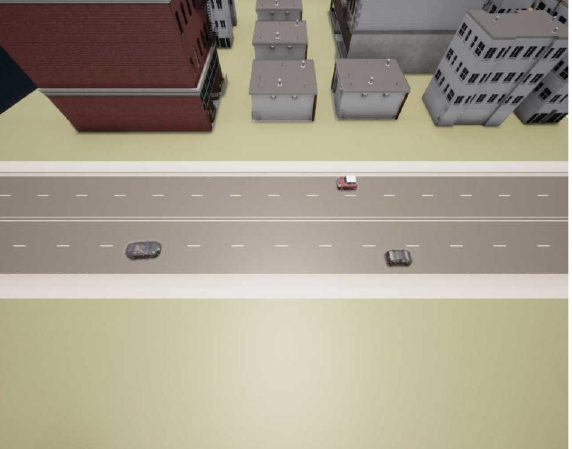}} 
    \subfloat[\label{fig:sim_env_wi}The 3D model of the scenario in Wireless InSite.]{\hspace{1mm}
  \includegraphics[width=0.45\linewidth]{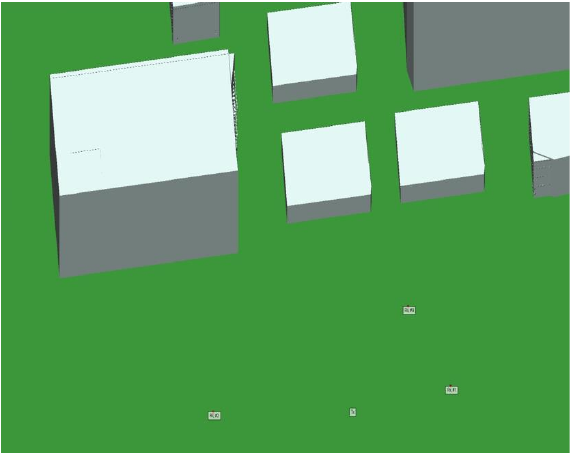}} 
    \caption{The simulated environment in CARLA and Wireless InSite. The environmental buildings and vehicles in Wireless InSite are synchronized with those in CARLA at every simulation frame.}
    \label{fig:sim_env}
\end{figure}

As shown in Fig.~\ref{fig:sim_env}, we consider a V2I communication scenario on a bidirectional straight road, where a roadside BS equipped with an RGB camera is deployed at the coordinates $(-165.9,-77.5)$ in CARLA to serve the passing vehicles. We adopt random types of vehicles with different sizes and appearances, e.g., cars, vans, and trucks, and random driving speeds with a maximum speed of $54$~km/h to verify the generalization
capability of our proposed STAF.

\subsubsection{Multimodal Data Generation}
\label{subsubsec:sensing_gen}
The traffic flow is generated by the SUMO software, which automatically controls the identities, types, speeds, and locations of all vehicles. SUMO is co-simulated with CARLA with a fixed simulation step of $T_{s}=1$~ms, which defines the base timeline of the platform, i.e., the $j$-th simulation frame corresponds to time $jT_{s}$. For the visual and positional data, the RGB camera of the BS is located at the coordinates $(-165.9,-77.5,25)$ in CARLA, i.e., at a height of $25$~m, and faces toward the road with a pitch angle of $-60^\circ$. The camera has a field of view (FoV) of $120^\circ$ and captures an image $\mathcal{I}_j$ with a resolution of $1280\times720$ pixels at the $j$-th frame. In addition, a vehicle state set $\mathcal{P}_j$ is collected by directly extracting the identities and 3D locations of all vehicles from SUMO and CARLA. Accordingly, the RGB observations $\mathbf{x}_{\mathrm{rgb},i}$ and positional observations $\mathbf{x}_{\mathrm{xyz},i}$ in $\mathcal{E}_m(t;T_h)$ are directly taken from $\mathcal{I}_j$ and the MU location in $\mathcal{P}_j$, respectively. 

For the wireless channel data, Wireless InSite is utilized to generate the attenuation, angle, and delay parameters of the signal paths according to the parameters in Table~\ref{tab:wi_params}, from which the wireless channels are obtained according to \eqref{eq2}. Since mmWave channels are highly correlated with the surrounding environment, environmental buildings and vehicles in Wireless InSite are completely synchronized with those in the CARLA, as shown in Fig.~\ref{fig:sim_env}. The BS is equipped with a ULA with $N_a=128$ antenna elements, which is installed $0.2$~m above the camera, and each vehicle is equipped with an omnidirectional antenna located $0.1$~m above its roof. At every frame, a ray-tracing simulation is performed to generate a channel set $\mathcal{C}_j$ containing the channels between the BS and all vehicles at the $j$-th frame. Based on the channel of the MU in $\mathcal{C}_j$, the beam measurement vector $\mathbf{x}_{\mathrm{bm},i}$ is obtained by the sparse beam sweeping in \eqref{eq:channel_feat}.
\begin{table}[!t]
\centering
\caption{Parameters of Wireless InSite for Ray Tracing}
\label{tab:wi_params}
\begin{tabular}{|c|c|}
\hline
\textbf{Parameter} & \textbf{Value} \\ \hline
Carrier Frequency & $28$~GHz \\ \hline
Propagation Model & X3D \\ \hline
Building Material & Concrete \\ \hline
Vehicle Material & Metal \\ \hline
Maximum Number of Reflections & $6$ \\ \hline
Maximum Number of Diffractions & $1$ \\ \hline
Maximum Paths Per Receiver Point & $5$ \\ \hline
\end{tabular}
\end{table}

\begin{figure}[!t]
    \centering
    \includegraphics[width=\linewidth]{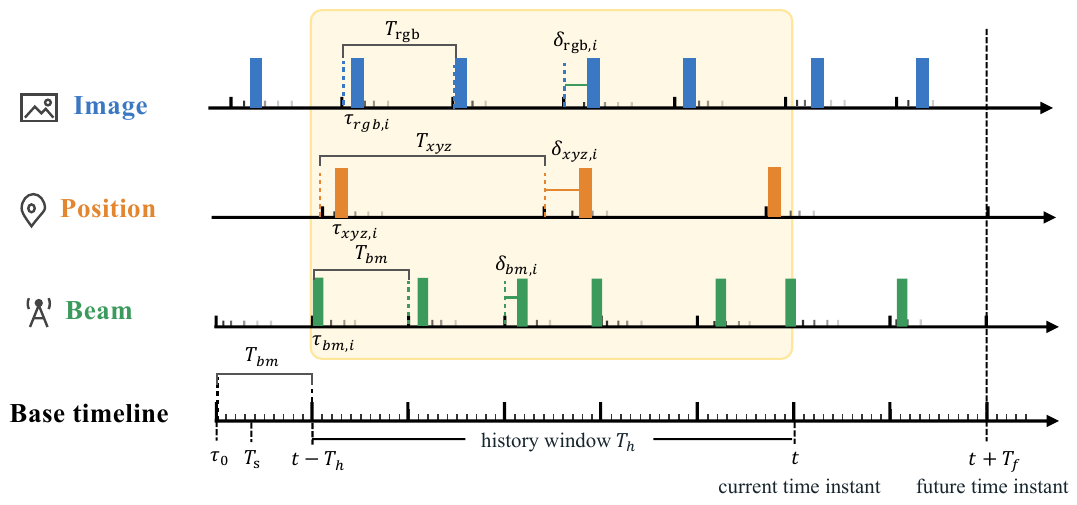}
    \caption{Illustration of the asynchronous dataset generation. Each modality is sampled from the base timeline with its own sampling interval and random delay perturbations.}
    \label{fig:async_sampling}
\end{figure}

\subsubsection{Asynchronous Dataset Generation}
\label{subsubsec:dataset_gen}
To simulate the traffic flow, we randomly generate $30$ vehicles at the entrances of the traffic lanes for initialization, and data collection begins once the vehicles enter the FoV of the camera. Since vehicles' trajectories and spatiotemporal distributions are affected by their initial conditions (e.g., speeds and locations), we carry out two different traffic flows with different vehicle initializations, called the training traffic flow and the testing traffic flow, to construct the synchronous training base dataset $\mathcal{S}^{\mathrm{t\&v}}$ and the testing base dataset $\mathcal{S}^{\mathrm{test}}$, respectively. Each traffic flow contains $N_s=30000$ frames on the base timeline, i.e., $30$~s, and all modalities are available at every frame, i.e., $\mathcal{S}=\{(\mathcal{I}_j,\mathcal{P}_j,\mathcal{C}_j)\}_{j=1}^{N_s}$ with $\mathcal{S}\in\{\mathcal{S}^{\mathrm{t\&v}},\mathcal{S}^{\mathrm{test}}\}$.

Based on $\mathcal{S}^{\mathrm{t\&v}}$ and $\mathcal{S}^{\mathrm{test}}$, the asynchronous datasets $\mathcal{D}^{\mathrm{t\&v}}$ and $\mathcal{D}^{\mathrm{test}}$ are constructed as follows for training and testing, respectively. First of all, each vehicle that appears in the FoV of the camera is treated as the MU in turn, while the other vehicles serve as mobile scatterers. For each such vehicle, the segment of $\mathcal{S}$ spanning the consecutive frames during which it stays in the FoV is clipped out as a trajectory, and the $n$-th trajectory is denoted by $\mathcal{S}_{n}\subseteq\mathcal{S}$. Then, each modality in $\mathcal{S}_{n}$ is downsampled according to its own sampling rate $f_m$, i.e., with the sampling interval $T_m=1/f_m$, as illustrated in Fig.~\ref{fig:async_sampling}, which yields the asynchronous observation sequence of modality $m$ along the trajectory. The timestamp of the $i$-th observation of modality $m$ is generated as
\begin{equation}\label{eq:async_sampling}
    \tau_{m,i}=\tau_{0}+(i-1)T_m+\delta_{m,i}, \quad i\in\mathbb{Z}^{+},
\end{equation}
\noindent where $\tau_{0}$ is the time of the first frame in $\mathcal{S}_{n}$. The random delay perturbation $\delta_{m,i}$ follows a truncated half-Gaussian distribution, i.e.,
\begin{equation}\label{eq:delay}
    \delta_{m,i}=T_{s}\left\lfloor\frac{|u_{m,i}|}{T_{s}}\right\rceil,\quad u_{m,i}\sim\mathcal{N}\!\left(0,\bar{\delta}_m^2\right),\ |u_{m,i}|\le\bar{\delta}_m,
\end{equation}
\noindent where $\lfloor\cdot\rceil$ denotes rounding to the nearest integer, and $\bar{\delta}_m$ is the maximum delay perturbation of modality $m$.

In the considered beam management scheme, the BS performs the sparse beam sweeping periodically with the reporting periodicity $T_{\mathrm{bm}}$. Each time a sparse beam measurement is completed and fed back to the BS, a beam prediction is triggered, and the observations of all modalities within the history window $[t-T_{h},t]$, i.e., the asynchronous observation sequences $\mathcal{E}_m(t;T_h)$ in \eqref{eq:event_stream}, are utilized to predict the optimal beam at the future instant $t+T_{f}$. Accordingly, the samples of the $n$-th trajectory are constructed by sliding a window of width $T_{h}+T_{f}$ along $\mathcal{S}_{n}$ with a step of $T_{\mathrm{bm}}$. At each prediction instant $t$, a sample is collected as
\begin{equation}\label{eq:sample}
    \mathcal{D}_{n}(t)=\left(\left\{\mathcal{E}_m(t;T_h)\right\}_{m\in\mathcal{M}},\ k^{\star}(t+T_{f})\right), 
\end{equation}
\noindent where the multimodal observations $\{\mathcal{E}_m(t;T_h)\}_{m\in\mathcal{M}}$ serve as the input, and the optimal beam $k^{\star}(t+T_{f})$ in \eqref{eq:opt_beam} serves as the label. All samples of the $n$-th trajectory form the sample set $\mathcal{D}_{n}$. Since $\mathcal{S}^{\mathrm{t\&v}}$ and $\mathcal{S}^{\mathrm{test}}$ come from two independent traffic flows with different vehicle initializations, the trajectories of the two flows are disjoint, and the sample sets of all trajectories in each flow constitute the asynchronous datasets $\mathcal{D}^{\mathrm{t\&v}}$ and $\mathcal{D}^{\mathrm{test}}$, respectively.

Finally, $\mathcal{D}^{\mathrm{t\&v}}$ is divided into the training subset $\mathcal{D}^{\mathrm{train}}$ and the validation subset $\mathcal{D}^{\mathrm{valid}}$ with a ratio of $8:2$. The STAF framework is trained and validated on $\mathcal{D}^{\mathrm{train}}$ and $\mathcal{D}^{\mathrm{valid}}$, respectively, and then evaluated on $\mathcal{D}^{\mathrm{test}}$ with fixed parameters.

\subsection{Evaluation Metrics and Conditions}
\label{subsec:eval_metrics}
The beam prediction performance of the STAF framework is measured by the Top-$\bar{K}$ accuracy, and is evaluated under the following conditions, i.e., the asynchrony of the sampling patterns, the strength of the random delays, and the observation noise of each modality, which are defined as follows.

\emph{Top-$\bar{K}$ Accuracy:} The Top-$\bar{K}$ accuracy \cite{zecchin2022lidar} is defined as the percentage of the testing samples where the optimal ground-truth beam $k^{\star}(t+T_{f})$ is within the $\bar{K}$ predictive beams with the highest probabilities in \eqref{eq:beam_prob}.

\emph{Asynchrony Degree:} Due to the different sampling rates, the observations retrieved by \eqref{eq:nearest} for the same reference instant are generally captured at different times across modalities. Since a beam prediction is triggered every $T_{\mathrm{bm}}$, the temporal offsets in \eqref{eq:offset} repeat with the period $\mathrm{lcm}(T_{\mathrm{rgb}},T_{\mathrm{xyz}},T_{\mathrm{bm}})$, where $\mathrm{lcm}(\cdot)$ denotes the least common multiple, and thus each period contains $J=\mathrm{lcm}(T_{\mathrm{rgb}},T_{\mathrm{xyz}},T_{\mathrm{bm}})/T_{\mathrm{bm}}$ prediction instants. Accordingly, the asynchrony degree is defined as the average gap between the temporal offsets of every two modalities over all reference instants and the $J$ prediction instants within one period, i.e.,
\begin{multline}\label{eq:async_degree}
\eta = \frac{1}{\binom{|\mathcal{M}|}{2}JN_{r}} 
\sum_{j=1}^{J}\sum_{n=1}^{N_{r}} \\
\sum_{\{m,m'\}\subseteq\mathcal{M}} 
|\epsilon_{m,n}(t + jT_{\mathrm{bm}}) - \epsilon_{m',n}(t + jT_{\mathrm{bm}})|,
\end{multline}
\noindent where $\binom{|\mathcal{M}|}{2}$ is the number of modality pairs, and $\epsilon_{m,n}(t)$ denotes the temporal offset in \eqref{eq:offset} obtained at the prediction instant $t$. Since the temporal offsets are normalized by $T_{h}$, $\eta\in[0,1]$ depends only on the sampling rates of modalities, and $\eta=0$ when all modalities share the same sampling interval.

\emph{Delay Perturbation Ratio:} To impose random delays of comparable strength on modalities with different sampling intervals, the maximum delay perturbation in \eqref{eq:delay} is set proportional to the sampling interval of each modality, i.e., $\bar{\delta}_m=\xi T_m$, where $\xi\in[0,1)$ is the delay perturbation ratio (DPR). The delay perturbations are drawn independently for each sample in \eqref{eq:sample}, and the observations whose perturbed timestamps exceed the prediction instant $t$ are excluded from $\mathcal{E}_m(t;T_h)$.

\emph{Observation Noise:} In practical systems, the observations of each modality are inevitably corrupted by its own observation noise. To evaluate the robustness of the STAF framework, the noisy observations of each modality are emulated as follows. For the sparse beam sweeping, the AWGN in \eqref{eq1} is characterized by the SNR $\gamma_{\mathrm{bm}}$, i.e.,
\begin{equation}\label{eq:snr}
    \gamma_{\mathrm{bm}}=\frac{\mathbb{E}\left\{\max_{k}\left|\mathbf{h}^{H}\mathbf{f}_k\right|^2\right\}}{\sigma^2}.
\end{equation}
For the positional observations, the GPS error is characterized by its standard deviation $\sigma_{\mathrm{xyz}}$ in meters. The elements of the position error vector are assumed to be independent and identically distributed with zero mean, i.e.,
\begin{equation}\label{eq:gps_noise}
    \mathbf{x}_{\mathrm{xyz},i}\leftarrow\mathbf{x}_{\mathrm{xyz},i}+\mathbf{n}_{\mathrm{xyz},i},\quad \mathbf{n}_{\mathrm{xyz},i}\sim\mathcal{N}\!\left(\mathbf{0},\frac{\sigma_{\mathrm{xyz}}^2}{3}\mathbf{I}_3\right).
\end{equation}
For the RGB images, the imaging noise is characterized by the standard deviation of the additive Gaussian noise, i.e.,
\begin{equation}\label{eq:rgb_noise}
    \mathbf{x}_{\mathrm{rgb},i}\leftarrow \left(\mathbf{x}_{\mathrm{rgb},i}+\mathbf{n}_{\mathrm{rgb},i}\right),
\end{equation}
\noindent where the elements of $\mathbf{n}_{\mathrm{rgb},i}$ are independently drawn from $\mathcal{N}(0,\sigma_{\mathrm{rgb}}^2)$.

\subsection{Hyper-Parameter Settings}
\label{subsec:hyper}
The parameters are set as follows: the DFT codebook size $K=128$ and the number of sparse beams $P=16$; $T_{\mathrm{bm}}=50$~ms; $(T_{\mathrm{rgb}},T_{\mathrm{xyz}})$ is selected from $\{(50,50),\allowbreak(50,80),\allowbreak(60,100),\allowbreak(90,150),\allowbreak(80,200),\allowbreak(100,250)\}$~ms for the evaluation of the asynchrony degree, corresponding to $\eta\in\{0,\allowbreak 0.03,\allowbreak 0.045,\allowbreak 0.071,\allowbreak 0.090,\allowbreak 0.110\}$; $\xi\in\{0,0.04,\ldots,0.4\}$ for the evaluation of the DPR; $\gamma_{\mathrm{bm}}\in\{0, 5,\ldots,30\}$~dB, $\sigma_{\mathrm{xyz}}\in\{0,0.5,\ldots,2\}$~m, and $\sigma_{\mathrm{rgb}}\in\{0,5,10,15,20,30,40\}$ for the evaluation of the observation noise. The numbers of samples in $\mathcal{D}^{\mathrm{train}}$, $\mathcal{D}^{\mathrm{valid}}$, and $\mathcal{D}^{\mathrm{test}}$ are $5007$, $1252$, and $1680$, respectively. Unless otherwise specified, the default noise configuration is $\sigma_{\mathrm{rgb}}=0$, $\sigma_{\mathrm{xyz}}=1$~m, and $\gamma_{\mathrm{bm}}=25$~dB.

The history window length and the prediction horizon are set to $T_{h}=500$~ms and $T_{f}=400$~ms, respectively. 
As shown in Table~\ref{tab:history_window}, a short history window with $T_{h}\le 400$~ms contains too few positional observations, which limits the contribution of the Position modality and degrades the prediction accuracy. 
Increasing $T_{h}$ to $500$~ms provides sufficient positional observations and improves the accuracy to $74.32\%$, whereas further increasing $T_{h}$ brings marginal or even negative gains and also increases the inference overhead. Therefore, $T_{h}=500$~ms is selected as a balance between prediction accuracy and computational cost. Moreover, $T_{f}=400$~ms is chosen to cover a typical beam update interval in mmWave systems.

\begin{table}[!t]
\centering
\caption{Top-$1$ Beam Prediction Accuracy versus History Window Length $T_{h}$ under default noise configuration and asynchrony degree $\eta=0.09$, i.e., $(T_{\mathrm{rgb}},T_{\mathrm{xyz}})=(80,200)$~ms}
\label{tab:history_window}
\begin{tabular}{|c|c|}
\hline
\textbf{History Window $T_{h}$ (ms)} & \textbf{Top-1 Accuracy (\%)} \\ \hline
300 & 68.62 \\ \hline
400 & 70.75 \\ \hline
500 & 74.32 \\ \hline
600 & 75.30 \\ \hline
700 & 72.71 \\ \hline
\end{tabular}
\end{table}   

\begin{table}[!t]
\centering
\caption{Hyper-Parameters of the STAF Framework}
\label{tab:hyper}
\begin{tabular}{|c|c|}
\hline
\textbf{Parameter} & \textbf{Value} \\ \hline
\multicolumn{2}{|c|}{\textbf{Network}} \\ \hline
Feature dimension $D$ & $96$ \\ \hline
Maximum number of tracklets $N_{\mathrm{tr}}$ & $8$ \\ \hline
Size-consistency weight $\lambda_s$ & $0.25$ \\ \hline
Image patch size $H_{c}\times W_{c}$ & $45\times80$ \\ \hline
Number of reference instants $N_{r}$ & $11$ \\ \hline
Number of decoding steps $Q$ & $8$ \\ \hline
\multicolumn{2}{|c|}{\textbf{Training}} \\ \hline
Optimizer & AdamW \\ \hline
Learning rate & $3\times10^{-4}$ \\ \hline
Weight decay & $10^{-3}$ \\ \hline
Batch size & $32$ \\ \hline
Number of epochs & $160$ \\ \hline
Weighting coefficient $\lambda$ & $0.1$ \\ \hline
\end{tabular}
\end{table}

The network hyper-parameters and the training details of the proposed STAF are listed in Table~\ref{tab:hyper}. The CNN in the visual encoder consists of $3$ convolutional layers, whose (input channels, output channels, kernel size, stride) are $(3,16,5,2)$, $(16,32,3,2)$, and $(32,D,3,2)$, respectively, each followed by a GELU activation. The output feature map is adaptively average-pooled to a size of $4\times8$ and mapped by a Fully Connected (FC) layer with GELU to a $D$-dimensional feature, which is concatenated with $\bm{\psi}_i$ and fed into the MLP in \eqref{eq:visual_feat}, i.e., an FC layer with $D$ neurons and GELU activation. The MLPs in the positional and beam measurement encoders consist of two FC layers with GELU activations, whose numbers of neurons are $(D,D)$ and $(4D,D)$, respectively. For RABF, the MLP in \eqref{eq:fused} consists of two FC layers with $4D$ and $2D$ neurons and a GELU activation in between. In the beam prediction module, $\mathrm{GRU}_{e}$ takes the $2D$-dimensional fused feature as input with a hidden size of $D$, and $\mathrm{GRU}_{d}$ also has a hidden size of $D$. The classification head $\mathcal{H}(\cdot)$ consists of layer normalization and two FC layers with $2D$ and $K$ neurons, with a GELU activation in between. 

\subsection{Performance Evaluation}
\label{subsec:perf}
\begin{figure}[!t]
    \centering
    \includegraphics[width=\linewidth]{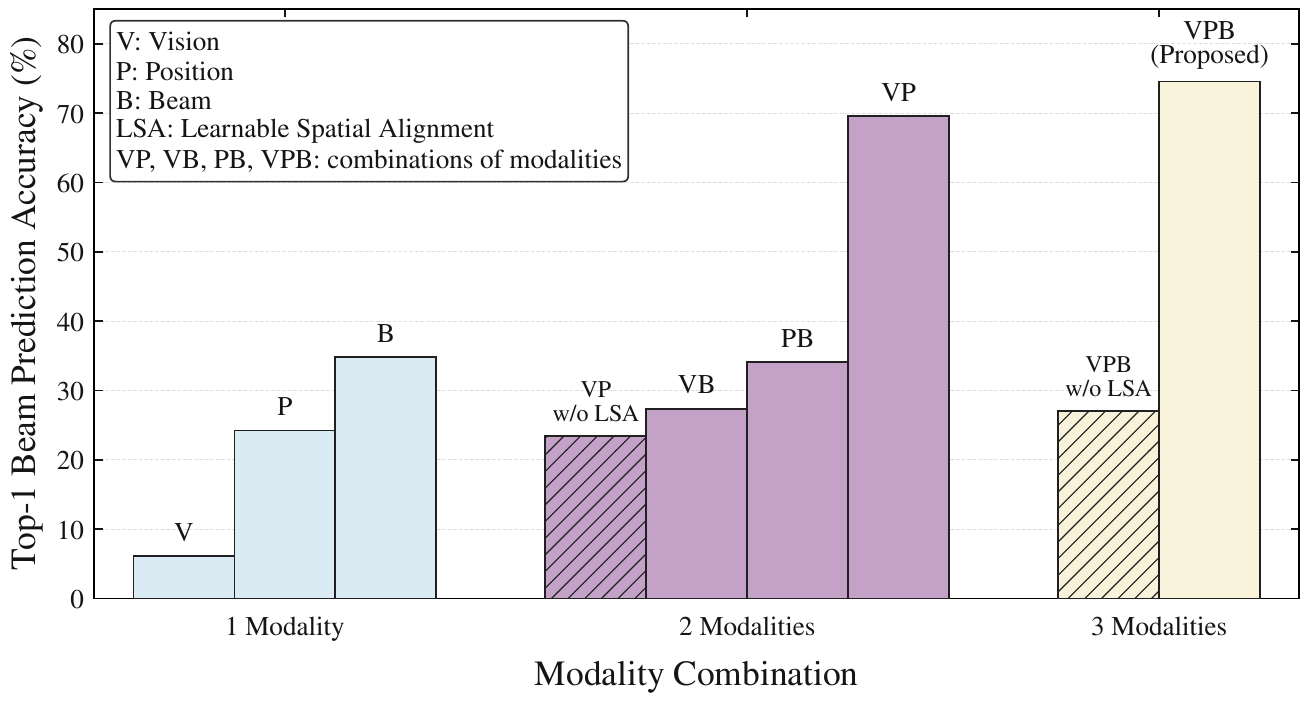}
    \caption{Top-$1$ beam prediction accuracy versus modality combination, where w/o LSA denotes that the LSA scheme is removed.}
    \label{fig:acc_modality}
\end{figure}

Unless otherwise specified, we use the default noise configuration, i.e., $\sigma_{\mathrm{rgb}}=0$, $\sigma_{\mathrm{xyz}}=1$~m, and $\gamma_{\mathrm{bm}}=25$~dB. We first compare the Top-$1$ beam prediction accuracy of the STAF framework with different modality combinations to verify the necessity of multimodal fusion and the LSA scheme. Here, Vision, Position, and Beam refer to the RGB images, the GPS positions, and the sparse beam measurements, respectively. Since the MU cannot be identified in the image without the Position modality, the visual encoder is replaced by a ResNet-18 \cite{he2016deep} for Vision and Vision+Beam experiments. Similarly, for the variants without LSA, we omit both the learnable affine transformation and the user identification step, and encode the image with ResNet-18. The remaining variants keep the same structure applicable to their input modalities as the proposed STAF. 

As shown in Fig.~\ref{fig:acc_modality}, with a single modality, the Top-$1$ accuracy is only $6.1\%$, $24.2\%$, and $34.8\%$ for Vision, Position, and Beam, respectively, since Vision can hardly distinguish the MU from other similar-looking mobile vehicles, Position suffers from inevitable positioning errors, and Beam only observes $P=16$ of the $K=128$ beams with noise interference. Position+Beam achieves only $34.1\%$ due to the lack of texture-rich and precise visual observations, and Vision+Beam achieves only $27.4\%$ since the abundant features of irrelevant visually detected objects mislead the network prediction. In contrast, Vision+Position achieves $69.5\%$, outperforming Vision and Position by $63.4$ and $45.3$ percentage points, respectively, as the positional observations identify the MU in the image, while the visual patch provides the fine-grained position and the surroundings of the MU. By further incorporating Beam, the proposed Vision+Position+Beam attains the highest accuracy of $74.5\%$, which indicates that the in-band beam measurements complement the out-of-band observations. However, without LSA, the Top-$1$ accuracy drops to $23.4\%$ for Vision+Position and $27.1\%$ for Vision+Position+Beam, since the visual observations cannot be associated with the MU under spatial misalignment and instead degrade the prediction performance. Therefore, both the fusion of all three modalities and the LSA scheme are necessary for accurate beam prediction.

\begin{figure}[!t]
    \centering
    \includegraphics[width=\linewidth]{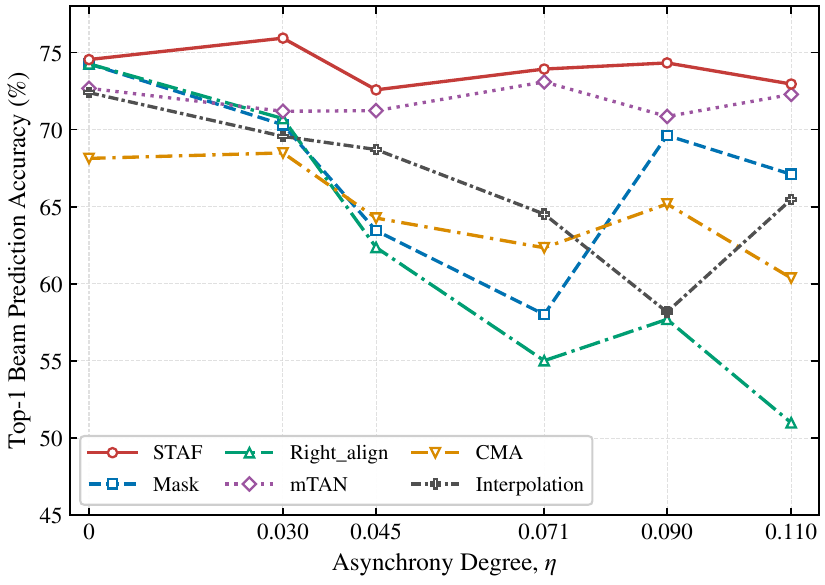}
    \caption{Top-$1$ beam prediction accuracy versus asynchrony degree $\eta$, where DPR $\xi=0$.}
    \label{fig:acc_async}
\end{figure}
\begin{figure}[!t]
    \centering
    \includegraphics[width=\linewidth]{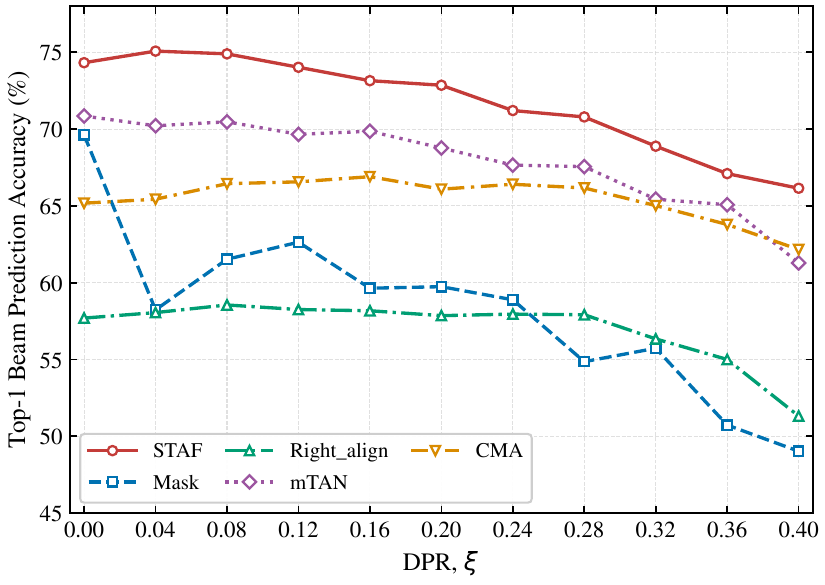}
    \caption{Top-$1$ beam prediction accuracy versus DPR $\xi$, where asynchrony degree $\eta=0.09$, i.e., $(T_{\mathrm{rgb}},T_{\mathrm{xyz}})=(80,200)$~ms.}
    \label{fig:acc_dpr}
\end{figure}

Then, to verify the effectiveness of the asynchronous temporal alignment and fusion design, the proposed STAF framework is compared with both conventional methods without a specific design for temporal asynchrony and state-of-the-art (SOTA) methods specifically designed for asynchronous fusion in other fields. For ``Mask'', ``Right\_align'', and mTAN, we only replace the ATA scheme of STAF, while for CMA, we replace both the ATA and RABF schemes. The remaining modules of STAF are kept unchanged. The compared conventional methods include:
\begin{itemize}
    \item \textbf{``Mask''} assigns to each reference instant $t_n$ the latest observation within $(t_{n-1},t_n]$, and the reference instants without observations are zero-filled and indicated by a validity mask. 
    \item \textbf{``Right\_align''} arranges the latest $N_{r}$ observations of each modality before $t$ to the $N_{r}$ reference instants in chronological order regardless of their timestamps, where the observations earlier than the history window are used to complete the $N_{r}$ reference instants when the observations within the window are insufficient.
    \item \textbf{``Interpolation''} linearly interpolates the raw observations at each reference instant from the two temporally adjacent observations.
\end{itemize}
\noindent The compared asynchronous fusion methods include:
\begin{itemize}
    \item \textbf{The Multi-Time Attention Networks (mTAN)} \cite{shukla2021multitime} aggregate the multimodal observations at each reference instant via the attention between the learnable time embeddings of the reference instant and the timestamps.
    \item \textbf{The Cross-Modal Attention (CMA)} \cite{liang2021attention} replaces both ATA and RABF with cross-modal attention, where the positional features serve as the queries to attend to the visual and beam measurement features, and the attended features are concatenated with the positional features and fed into the same beam prediction module.
\end{itemize}

\begin{figure*}[!t]
    \centering
    \subfloat[]{\includegraphics[width=0.32\textwidth]{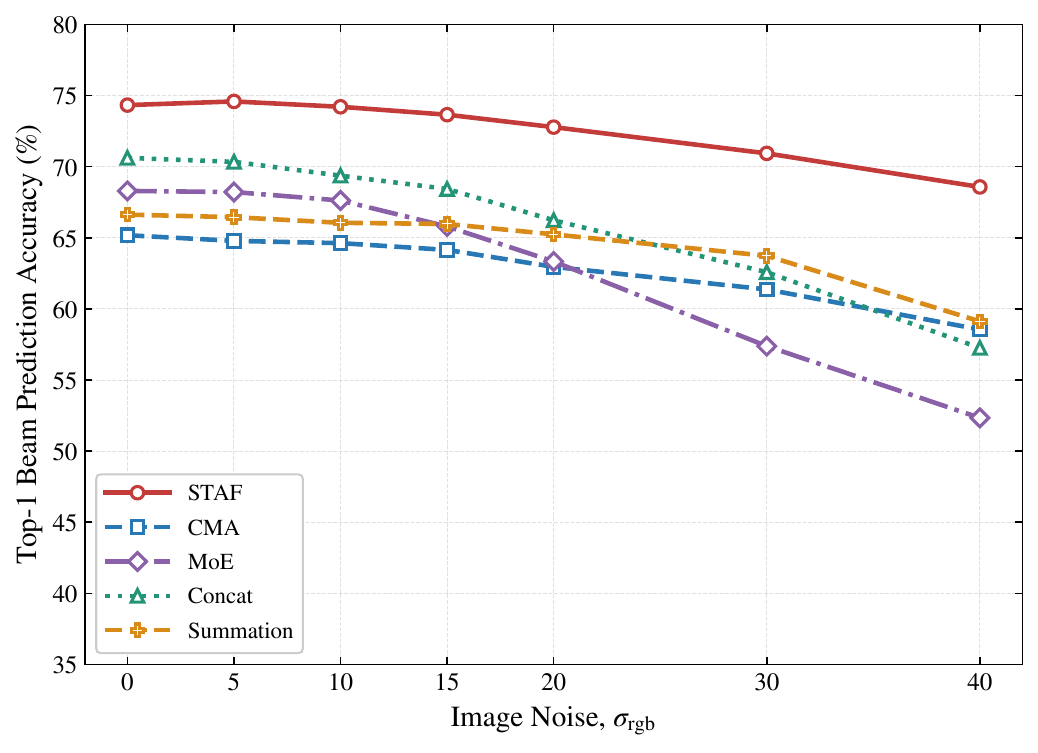}\label{fig:acc_noise_img}}
    \hfill
    \subfloat[]{\includegraphics[width=0.32\textwidth]{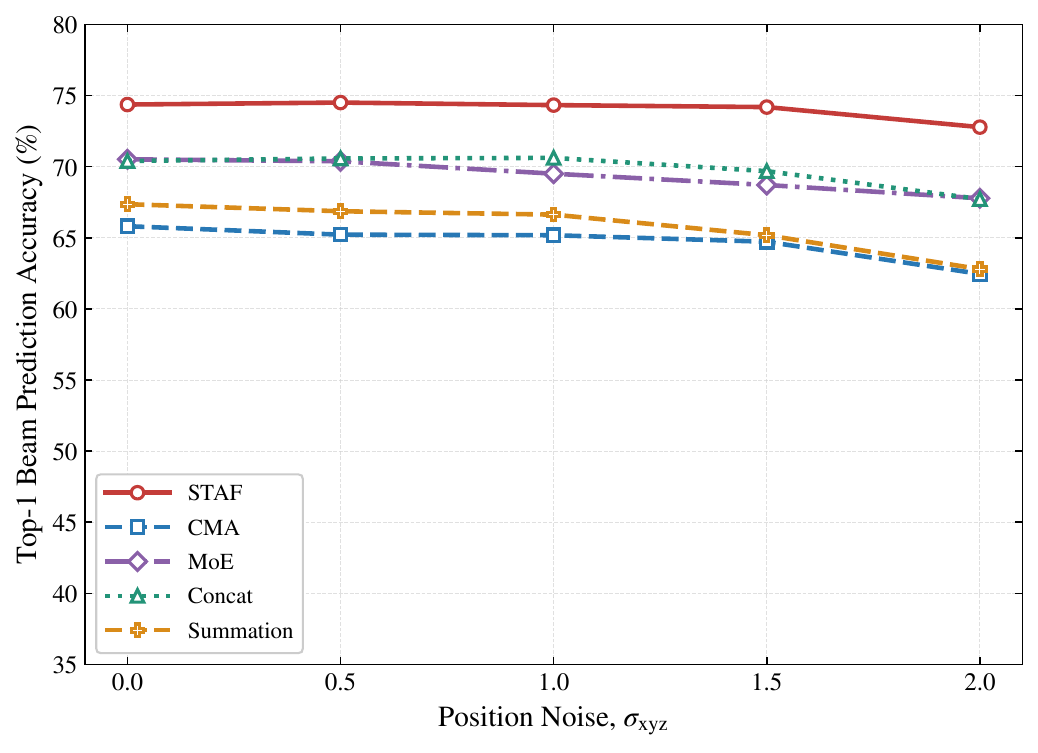}\label{fig:acc_noise_pos}}
    \hfill
    \subfloat[]{\includegraphics[width=0.32\textwidth]{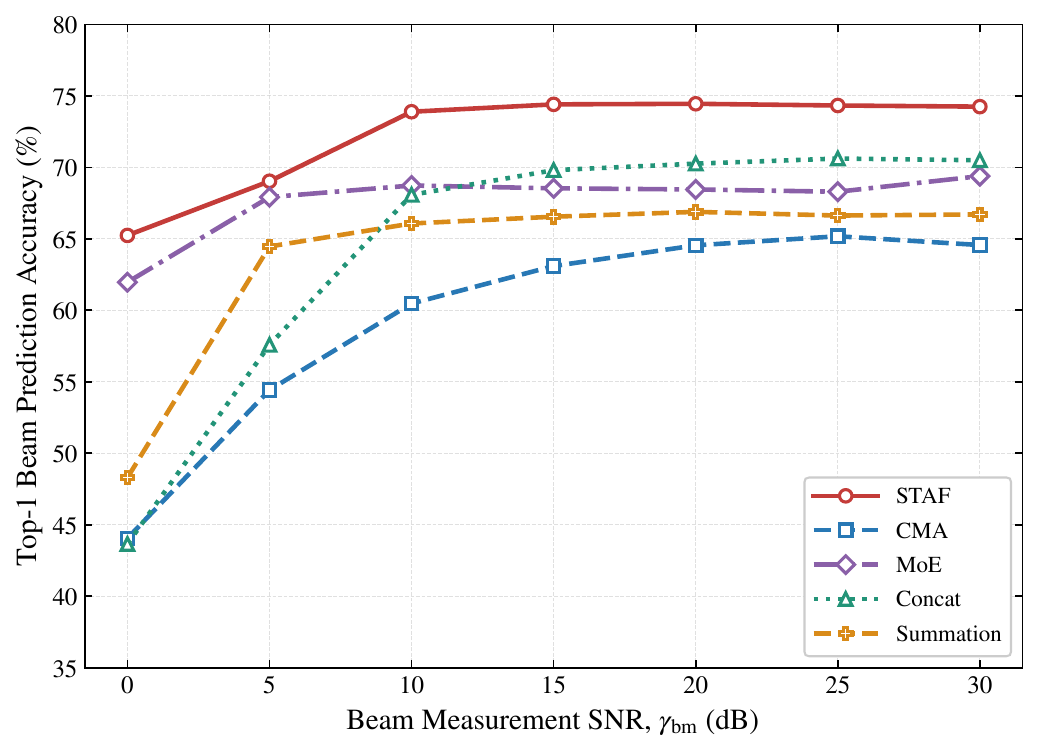}\label{fig:acc_noise_ch}}
    \caption{Top-$1$ beam prediction accuracy versus the observation noise of (a) Vision, (b) Position, and (c) Beam under synchronous sampling, where the noise of the other modalities is kept at $\sigma_{\mathrm{rgb}}=0$, $\sigma_{\mathrm{xyz}}=1$~m, and $\gamma_{\mathrm{bm}}=25$~dB.}
    \label{fig:acc_noise}
\end{figure*}

As shown in Fig.~\ref{fig:acc_async}, when $\eta=0$, i.e., all modalities are synchronously sampled, STAF, ``Mask,'' and ``Right\_align'' achieve comparable Top-$1$ beam prediction accuracy of $74.5\%$, $74.3\%$, and $74.3\%$, respectively. As $\eta$ increases, the conventional methods suffer from considerable accuracy degradation since they lack a specific design for temporal asynchrony. Specifically, the accuracy of ``Right\_align'' drops to $51.0\%$ at $\eta=0.110$, since the observations aligned to the same reference instant are captured at different instants across modalities, which introduces temporal ambiguity. 
``Mask'' and ``Interpolation'' place the observations according to their timestamps, but their accuracy fluctuates considerably with $\eta$, with minima of $58.0\%$ and $58.2\%$, respectively, since the zero-filled reference instants break the continuity of the feature sequence, and the linearly interpolated observations deviate from the actual MU state when the adjacent observations are far apart. Among the SOTA asynchronous fusion methods, CMA achieves only $60.4\%$ to $68.5\%$, since the cross-modal attention relies only on the feature content and discards the temporal offsets between observations. mTAN computes the attention weights from the timestamps and thus remains within $70.8\%$ to $73.0\%$ over all $\eta$, but its accuracy is limited by its complex network structure, which is prone to overfitting with limited training samples. In contrast, our proposed STAF framework achieves the highest accuracy at all $\eta$ with a mean of $74.0\%$ and a range of $72.6\%$ to $75.9\%$, which demonstrates its high stability against the asynchrony degree. This is because ATA aligns each modality onto a uniform temporal grid via nearest-neighbor retrieval, providing a valid observation for each reference instant. Meanwhile, the decay factor and offset embedding encode the temporal offset into the aligned features, enabling them to perceive asynchrony and compensate for residual misalignment.

Fig.~\ref{fig:acc_dpr} further evaluates the robustness to random delay perturbations, where the models trained without delay perturbations are directly tested under different DPRs $\xi$. ``Mask'' is the most sensitive to random delays, whose accuracy drops sharply from $69.6\%$ to $58.2\%$ at $\xi=0.04$ and further to $49.0\%$ at $\xi=0.4$, since a slight delay can shift an observation across the boundary of adjacent reference instants, which changes the pattern of the zero-filled reference instants from that in training. ``Right\_align'' remains around $58\%$ for $\xi\leq0.28$, but drops to $51.3\%$ at $\xi=0.4$, since the large random delays further enlarge the differences among the capture instants of the observations right-aligned to the same reference instant, which aggravates the temporal ambiguity. CMA exhibits the smallest variation among all methods, i.e., within $62.2\%$ to $66.9\%$ across DPR levels, while mTAN degrades from $70.9\%$ to $61.3\%$. In contrast, STAF achieves the highest accuracy for all $\xi$, and still attains $66.2\%$ at $\xi=0.4$, outperforming CMA and mTAN by $4.0$ and $4.9$ percentage points, respectively. This is because ATA retrieves the nearest observation regardless of the delays and encodes the actual temporal offset, so that the random delays are reflected in the offset embedding instead of corrupting the feature sequence. Therefore, the ATA scheme enables STAF to effectively fuse the asynchronous multimodal observations under both heterogeneous sampling rates and random delays.

Finally, to verify the effectiveness of the RABF scheme, the proposed STAF framework is compared with the following baselines, where only the RABF scheme is replaced, while the LSA scheme, the modality-specific encoders, the ATA scheme, and the beam prediction module remain unchanged. CMA is also included for comparison.
\begin{itemize}
    \item \textbf{``Summation''} sums the temporally aligned features of the three modalities element-wise.
    \item \textbf{``Concat''} concatenates the temporally aligned features of the three modalities and fuses them via an MLP.
    \item \textbf{The Mixture-of-Experts (MoE)} \cite{zhang2026multimodal} processes each modality by an independent expert, and weights the outputs of the experts by a softmax router based on the features of all modalities.
\end{itemize}

Fig.~\ref{fig:acc_noise} evaluates the robustness to the observation noise. All models are trained under the default noise configuration, and the noise level of one modality is varied only during evaluation on $\mathcal{D}^{\mathrm{test}}$, while the others remain at the default levels. ``Summation'' and ``Concat'' fuse all modalities with fixed weights regardless of their observation quality, and thus suffer from considerable degradation as the noise increases. Specifically, as $\gamma_{\mathrm{bm}}$ decreases from $30$~dB to $0$~dB, the accuracy of ``Summation'' and ``Concat'' drops from $66.7\%$ and $70.5\%$ to $48.3\%$ and $43.7\%$, respectively, and ``Concat'' also drops from $70.6\%$ to $57.3\%$ as $\sigma_{\mathrm{rgb}}$ increases to $40$. MoE is robust to the beam measurement noise with $62.0\%$ at $\gamma_{\mathrm{bm}}=0$~dB owing to its modality-level routing, but drops sharply from $68.3\%$ to $52.3\%$ as the image-noise standard deviation increases from $0$ to $40$, since the experts process each modality independently, and the corrupted fine-grained visual information cannot be compensated for by the other modalities. CMA remains below $66\%$ in all cases and drops to $44.0\%$ at $\gamma_{\mathrm{bm}}=0$~dB, since its attention weights rely directly on the feature content that can be easily corrupted by the noise. In contrast, STAF achieves the highest accuracy under all noise conditions, and its accuracy drops by only $5.7$, $1.6$, and $9.0$ percentage points when $\sigma_{\mathrm{rgb}}$, $\sigma_{\mathrm{xyz}}$, and $\gamma_{\mathrm{bm}}$ reach $40$, $2$~m, and $0$~dB, respectively. This is because RABF adaptively weights each modality by its reliability score, which suppresses the corrupted modality, while the bilinear interactions enable the reliable modalities to complement the degraded one. Therefore, the RABF scheme enables STAF to fully exploit the complementary multimodal information and remain robust to the observation noise of each modality. 
\section{Conclusion}
\label{sec:conclusion}
In this paper, we investigated multimodal beam prediction with asynchronous observations, where RGB images, GPS positions, and sparse beam measurements are sampled at heterogeneous rates and subject to random delays. To this end, we proposed the STAF framework, in which the LSA scheme identifies the MU in the image plane via a learnable affine projection and tracklet association, the ATA scheme aligns the irregularly timestamped features onto a uniform temporal grid while encoding their temporal offsets, and the RABF scheme adaptively weights and couples the aligned modalities according to their reliability. We further developed a simulation platform that synthesizes asynchronous multimodal observation sequences with configurable sampling rates and random delays. Simulation results showed that STAF achieved a Top-$1$ accuracy of $74.3\%$ by fusing all three modalities, consistently outperformed both conventional and SOTA asynchronous fusion methods, and remained robust to varying asynchrony degree, DPRs, and observation noise of each modality. 

\bibliographystyle{IEEEtran}
\bibliography{Refs}

\end{document}